\documentclass[11pt,a4paper]{article}

\usepackage[T1]{fontenc}
\usepackage[utf8]{inputenc}
\usepackage{lmodern}
\usepackage[margin=25mm]{geometry}
\usepackage{microtype}
\usepackage{amsmath}
\usepackage{booktabs}
\usepackage{caption}
\usepackage{xcolor}
\usepackage{tikz}
\usetikzlibrary{positioning,arrows.meta,fit}
\usepackage[numbers,sort&compress]{natbib}
\usepackage[hidelinks]{hyperref}

\newif\ifsdr
\sdrtrue

\newcommand{\code}[1]{\texttt{#1}}

\title{\code{sori-metrics}: dependency-free Rust implementations of the 2f model,
  ViSQOL~v3 (audio mode) and Total NMR for objective music quality assessment}
\author{Heejin Park\\
  \small Independent researcher, Republic of Korea\\
  \small Lecturer, Seoul National University of Science and Technology\thanks{This work was done independently, outside the author's teaching appointment.}\\
  \small \href{mailto:p14jeffwest@gmail.com}{p14jeffwest@gmail.com} \quad ORCID \href{https://orcid.org/0009-0002-8969-5197}{0009-0002-8969-5197}}
\date{December 29, 2026}

\begin{document}
\maketitle

\begin{abstract}
Objective audio quality metrics sit inside the development loop of audio codecs, where every
change is scored on a test set and paired differences of a few tenths of a point decide what is
kept. Their reference implementations are Python or C++ tools that run as separate programs. We
present \code{sori-metrics}, a Rust library with no dependencies and no unsafe code that computes
three such metrics for music: the 2f model, which predicts a MUSHRA score from two model output
variables of the ITU-R BS.1387 (PEAQ\textsuperscript{\textregistered}) ear model; a ViSQOL~v3
audio-mode compatible MOS-LQO; and the BS.1387 noise-to-mask ratio Total NMR.\ifsdr{} It also
provides the BSS Eval v4 image criteria and SI-SDR.\fi{} The implementations were written from the
published descriptions; choices the texts leave open were fixed by comparing outputs, not code,
with the reference tools. On 23 public music items, 2f agrees with \code{seabass-2f} to a median of
0.011 MUSHRA points on 92 MP3 pairs (64--128~kbit/s) and 0.007 on 368 MP3, AAC and Opus pairs.
ViSQOL agrees with \code{visqol-python} to a median of 0.0054 MOS on the same 368 pairs (Pearson
0.99983) and with Google's official C++ program to 0.0054 on 184 pairs (largest 0.053);
\code{visqol-python} matches that program to within 0.005, and seven paired codec comparisons
reach the same conclusions as with \code{visqol-python}. Against GstPEAQ on 152 pairs, Total NMR
agrees to a median of 0.003~dB (largest 0.014~dB) and 2f to 0.003 MUSHRA points. Inputs are read
in 10-second pieces, so a 3.5-minute stereo pair is scored in 18~MiB (2f) and 53~MiB (ViSQOL), and
the library compiles to WebAssembly. A 3-minute pair takes 2.7~s (2f) and 7.9~s (ViSQOL) on one
core.
\end{abstract}

\section{Introduction}

When an audio codec reduces the bit rate of a music signal, it removes information that
listeners are not supposed to notice. Whether they notice is decided by listening tests such
as MUSHRA, which are slow and expensive. Codec developers therefore also use objective
metrics: programs that compare a coded signal with its original through a model of hearing and
predict the listening-test score. In an encoder project such a metric is run on every candidate
change, over a test set of tens of items, and the paired differences between two settings ---
often a few tenths of a MUSHRA or MOS point --- decide which setting is kept.

This use places three demands on a metric implementation. It must be \emph{faithful} to the
published method, because the differences it resolves are small; it must be \emph{fast}, because
hundreds of items are scored for each change; and it should be \emph{embeddable} in the codec's
own toolchain, including a browser where the codec may run as WebAssembly and choose among
candidate encodings on the user's machine. The established implementations are separate
programs in Python or C++. We found no Rust implementation of the PEAQ ear model or of the 2f
model on crates.io (December 2026), and the one ViSQOL port we found disagrees with
\code{visqol-python} by up to 1.4 MOS on music (Section~\ref{sec:validation}).

\code{sori-metrics} addresses this gap. Its contributions are:
\begin{itemize}
  \item independent, dependency-free Rust implementations of the 2f model~\cite{Kastner2019} on
    the BS.1387 Basic Version FFT ear model~\cite{BS1387}, of ViSQOL~v3 in audio
    mode~\cite{Hines2015ViSQOL,Hines2015Audio,Chinen2020}, and of Total
    NMR\ifsdr, together with the BSS Eval v4 image criteria~\cite{Vincent2006,Vincent2007,Stoter2018}
    and SI-SDR~\cite{LeRoux2019}\fi;
  \item a validation methodology that fixes every choice left open by the published texts from
    the \emph{outputs} of the reference tools, stage by stage, with the reference outputs
    bundled as test data;
  \item a memory design that reads the inputs piece by piece and never holds them whole, and
    reuse of the reference analysis when several candidates are compared with one original.
\end{itemize}
The library implements music (audio-mode) quality only; ViSQOL's speech mode is not implemented
and the metrics are not validated for speech.

\section{Background}

\paragraph{PEAQ ear model and 2f.} ITU-R BS.1387~\cite{BS1387} (PEAQ) defines ear models that
turn a reference and a test signal into model output variables (MOVs) and maps them to an
objective difference grade. Kastner and Herre~\cite{Kastner2019} proposed the 2f model to
estimate the subjective quality of separated audio sources: two MOVs of the Basic Version, the
average modulation difference \code{AvgModDiff1} and the average distorted block measure
\code{ADB}, combined by a fitted regression, predict a MUSHRA score. Torcoli et
al.~\cite{Torcoli2021} later compared objective measures on listening-test data from both audio
coding (seven tests) and source separation and found that the 2f model performed significantly
better than the others in both domains; this is the basis for using it on coded music. Total NMR, the noise-to-mask ratio of the same ear model, is a
further MOV that codec developers use on its own. Open implementations of PEAQ exist with the
analysis of Kabal~\cite{Kabal2002} and as GstPEAQ~\cite{Holters2015}. The Python package
\code{seabass-2f}~\cite{seabass2f} is a third-party implementation of 2f by authors other than
those of the model.

\paragraph{ViSQOL v3.} ViSQOL~\cite{Hines2015ViSQOL} compares spectrogram patches of the
reference and test signals with the neurogram similarity index measure (NSIM);
ViSQOLAudio~\cite{Hines2015Audio} adapts it to music and wide-band audio. Version~3
\cite{Chinen2020} uses a 32-band gammatone filter bank~\cite{Slaney1993} up to 24~kHz, 0.6~s
patches and a support-vector regression (SVR) from per-band similarities to MOS-LQO. Google
maintains the official implementation in C++. \code{visqol-python}~\cite{visqolpython} is a
third-party Python port; its documentation reports that 9 of 10 audio-mode conformance cases
give the same MOS as the expected values of the C++ version~3.3.3 and the tenth differs by
0.00012; on 184 pairs we found it within 0.005 MOS of the C++ program
(Section~\ref{sec:validation}). \code{visqol-rs}~\cite{visqolrs} is a third-party Rust port.

\ifsdr
\paragraph{Source separation criteria.} BSS Eval~\cite{Vincent2006} decomposes an estimated
source into target, interference and artifact components by least-squares projections onto
filtered versions of the reference sources; the \emph{image} criteria~\cite{Vincent2007} add a
spatial distortion term for multichannel sources. The version used in SiSEC
2018~\cite{Stoter2018} (``v4'') fits the distortion filters once per track and reports the median
of 1~s window scores. SI-SDR~\cite{LeRoux2019} replaces the filtered projection by a single
scale factor. The Python package \code{museval}~\cite{museval} is the common reference for v4.
\fi

\section{Design and implementation}

\begin{figure}[t]
\centering
\begin{tikzpicture}[
  node distance=4mm and 4.5mm,
  box/.style={draw, rounded corners=2pt, align=center, font=\footnotesize, minimum height=8mm,
    inner sep=3pt},
  io/.style={box, fill=black!6},
  arr/.style={-{Stealth[length=2mm]}}]
  \node[io] (in) {reference + test\\(\code{\&[f32]} or \code{Source})};
  \node[box, right=of in] (pieces) {10 s pieces\\(block reader)};
  \node[box, above right=4mm and 6mm of pieces] (ear) {FFT ear model\\(BS.1387 Basic)};
  \node[box, right=of ear] (movs) {MOVs: \code{AvgModDiff1},\\\code{ADB}, Total NMR};
  \node[io, right=of movs] (twof) {2f MUSHRA\\+ Total NMR};
  \node[box, below right=4mm and 6mm of pieces] (align) {global alignment,\\level matching};
  \node[box, right=of align] (gt) {32-band gammatone\\spectrogram};
  \node[box, right=of gt] (nsim) {0.6 s patches,\\NSIM per band};
  \node[io, below=of nsim] (mos) {SVR $\rightarrow$\\MOS-LQO};
  \draw[arr] (in) -- (pieces);
  \draw[arr] (pieces) |- (ear);
  \draw[arr] (ear) -- (movs);
  \draw[arr] (movs) -- (twof);
  \draw[arr] (pieces) |- (align);
  \draw[arr] (align) -- (gt);
  \draw[arr] (gt) -- (nsim);
  \draw[arr] (nsim) -- (mos);
\end{tikzpicture}
\caption{Signal flow. Both ear models are frame-by-frame filters fed from the same block
reader; the reference half of each path can be computed once and reused for many test signals
(\code{Reference} objects).}
\label{fig:flow}
\end{figure}
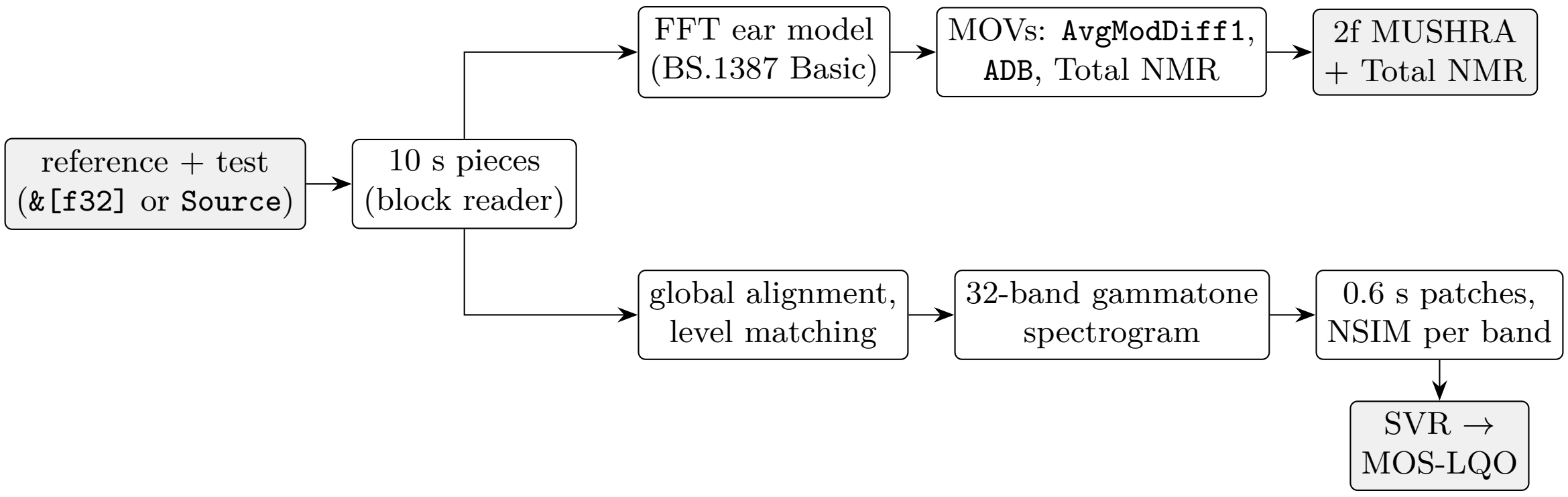

\paragraph{Structure.} The crate has one module per ear model (Figure~\ref{fig:flow}). The
\code{peaq} module implements the FFT ear model of BS.1387 Annex~2 (Basic Version) up to the
MOVs that 2f needs and Total NMR; \code{twof} maps \code{AvgModDiff1} and \code{ADB} to a MUSHRA
estimate with the published regression~\cite{Kastner2019}. The \code{visqol} module implements
the v3 audio mode: global alignment by cross-correlation, level matching, the gammatone
spectrogram (80~ms frames, 20~ms hop), patch comparison with NSIM, and the published SVR model,
which is bundled unchanged as data under its Apache-2.0 licence.
\ifsdr
The \code{separation} module implements BSS Eval v4 (image criteria) and SI-SDR; its
correlations use block FFTs and the block-Toeplitz normal equations of the filter fit (4096
unknowns for four stereo sources) are solved directly by a packed Cholesky factorisation.
\fi
Everything is written in safe Rust with no dependencies; a small radix-2 FFT is part of the
crate. The operation order is fixed, so the same input gives bit-identical output on the same
platform; between a native x86-64 build and WebAssembly the scores agree to about 15
significant digits, the last digit depending on the platform's mathematical library.

\paragraph{Fidelity defined by outputs.} The published texts leave choices open: frame
boundaries at the start of a signal, the edge handling of the $3\times3$ similarity window, the
silence floor of the spectrogram, the patch grid. We fixed each such choice by comparing with
the reference tools' \emph{outputs} on test signals, never by reading their source code, and
marked it in the code. The one exception is \code{visqol-rs}: parts of its code were read while it
was evaluated as a dependency, before this implementation started; no value or choice in this
crate rests on it. The test data bundle the reference outputs and, for ViSQOL, intermediate
values per stage (band centre frequencies, per-band similarities, patch positions), so each
stage is tested on its own. For example, the 3$\times$3 window must replicate its edge values;
zero padding changes the lowest and highest bands and moves MOS by up to 0.30 on 48 pairs.
\ifsdr
For BSS Eval v4, the outputs showed that each window is scored by filtering only the window's
segment of the reference signals (zero-padded) with the track-wide filters, and that a window
in which any reference source is silent is left unscored for every source.
\fi

\paragraph{Inputs are never held whole.} Both ear models are causal frame-based
filters. The library reads its inputs through a \code{Source} trait in 10~s pieces, and the
slice API reads the caller's interleaved buffer in place, without de-interleaved or \code{f64}
copies. The only length-dependent buffer is ViSQOL's global-alignment transform, which is
computed in place without tables (32~MiB for 3.5 minutes).

\paragraph{One reference, many candidates.} An encoder that tries several settings compares
each with the same original. \code{Reference} objects analyse the original once; the one-shot
functions use the same code path, so results are identical either way. Per-block and
per-window outputs locate where in a track a candidate is worst, which matters for music whose
coding errors are local.

\section{Validation}\label{sec:validation}

All comparisons use 23 public music clips of 10--15~s --- ODAQ~\cite{odaq} (10, 48~kHz),
vocadito~\cite{vocadito} (4, solo singing, 44.1~kHz) and OpenGameArt~\cite{opengameart} (9) ---
and coded versions of them. The set of codecs differs by metric:
\begin{itemize}
  \item 2f: 92 MP3 pairs (\code{sori-mp3} at 64, 96 and 128~kbit/s CBR, LAME at 128~kbit/s CBR)
    with full-precision reference values, from a separate encoding run (different encoder builds
    and decodes from the 368-pair set), and the 368 pairs of the ViSQOL set with reference
    values recorded by the measurement harness to three decimals;
  \item ViSQOL: 368 pairs, 16 decodes per item: \code{sori-mp3} and LAME at 64, 96 and 128~kbit/s
    CBR, Opus VBR and CBR at 64, 96 and 128~kbit/s, AAC at 64, 96 and 128~kbit/s, and AAC
    without PNS and intensity stereo at 128~kbit/s;
  \item Total NMR: 322 MP3 pairs, 14 settings: \code{sori-mp3} CBR at 96--192~kbit/s and VBR,
    LAME CBR at 128 and 192~kbit/s and VBR (\code{-V0}, \code{-V2}, \code{-V5});
  \item GstPEAQ (Total NMR and 2f): 152 pairs made in December 2026 from 19 of the clips (the
    vocadito clips could not be downloaded then), 8 decodes per item: \code{sori-mp3} CBR 64 and
    128~kbit/s, LAME CBR 64, 128 and 192~kbit/s and \code{-V2}, AAC 128 and Opus 128~kbit/s;
  \item Google ViSQOL C++ (commit \code{a1598b1}, built with Bazel~5.3.2 on Ubuntu~24.04): 184
    pairs made in December 2026 from all 23 clips, 8 decodes per item: LAME CBR 64, 128 and
    192~kbit/s and \code{-V2}, AAC 64 and 128 and Opus 64 and 128~kbit/s, stored as 16-bit WAV
    and scored by all three implementations; the C++ program ran with its default audio-mode
    settings through \code{{-}{-}batch\_input\_csv}.
\end{itemize}
The MP3 encoders are \code{sori-mp3}, an MP3 encoder developed by the author
(see \nameref{sec:ack}), and LAME~3.100 (\code{lame -b <k> {-}{-}cbr}). AAC is ffmpeg~6.1.1's native
encoder (\code{-c:a aac -b:a <k>k}, with \code{-aac\_pns 0 -aac\_is 0} for the variant), Opus is
libopus~1.4 through the same ffmpeg (\code{-c:a libopus -b:a <k>k}, with \code{-vbr off} for
CBR). Every original is resampled to 48~kHz and every coded file decoded to 48~kHz by ffmpeg's
default resampler; the decode is shifted by the lag of the cross-correlation maximum and cut to
the length of the original, with no gain matching, clipped to $\pm1$ and stored as float WAV.
Both channels are kept for 2f and Total NMR; ViSQOL scores their mean (mono), as
\code{visqol-python} is run with \code{mode="audio"} and a search window of 60. The repository's
test data record these settings with the reference values.
Table~\ref{tab:agreement} summarises the agreement.

\begin{table}[t]
\centering
\caption{Agreement with the reference tools (absolute differences of the final scores).}
\label{tab:agreement}
\small
\setlength{\tabcolsep}{4pt}
\begin{tabular}{@{}llrlll@{}}
\toprule
Metric & Reference & Pairs & Median $|\Delta|$ & Max $|\Delta|$ & Pearson \\
\midrule
2f (MUSHRA, 0--100) & \code{seabass-2f} 0.1.0 & 92 & 0.011 & 0.531 & 0.999994 \\
\quad all codecs & \code{seabass-2f}, 3 decimals & 368 & 0.007 & 0.506 & -- \\
ViSQOL (MOS, 1--5) & \code{visqol-python} 3.8.0 & 368 & 0.0054 & 0.053 & 0.99983 \\
\quad same & Google C++ & 184 & 0.0054 & 0.053 & 0.99986 \\
\quad \code{visqol-python} 3.8.0 & Google C++ & 184 & 0.0000 & 0.0048 & 0.9999997 \\
\quad \code{visqol-rs} 0.4.1\textsuperscript{a} & \code{visqol-python} 3.8.0 & 368 & 0.094 & 1.418 & 0.883 \\
2f from GstPEAQ MOVs & GstPEAQ 0.6.1 & 152 & 0.003 & 1.80 & 0.99990 \\
Total NMR (dB) & GstPEAQ 0.6.1 & 152 & 0.0033 & 0.014 & 0.9999998 \\
\quad same, own decodes & own Python\textsuperscript{b} & 322 & -- & $1.8\times10^{-14}$ & -- \\
\ifsdr
BSS Eval v4 SDR (dB, track) & \code{museval} 0.4.1 & 60 & $1.0\times10^{-13}$ & $2.7\times10^{-13}$ & -- \\
BSS Eval v4, all windows (dB) & \code{museval} 0.4.1 & 432 & -- & $2.9\times10^{-9}$ & -- \\
SI-SDR (dB) & \code{pb\_bss\_eval}~\cite{pbbsseval} 0.0.2 & 120 & -- & $2.7\times10^{-8}$\textsuperscript{c} & -- \\
\fi
\bottomrule
\end{tabular}
\par\smallskip\footnotesize \textsuperscript{a}Audio (full-band) mode, the same Google SVR
model file, 48~kHz mono mean, search window 60, arrays passed directly.
\textsuperscript{b}Written earlier in this project from the BS.1387 text; not independent.
\ifsdr
\textsuperscript{c}After the reference tool's $+10^{-8}$ floor on the
energy ratio; 0.0104~dB without it, only for two channels near $-54$~dB.
\fi
\end{table}

\paragraph{2f.} On the 92 MP3 pairs the median relative error is 0.043\,\% for \code{ADB} and
0.081\,\% for \code{AvgModDiff1}. On the 368 pairs the median difference is 0.007 for MP3, AAC
and Opus alike (largest 0.51 for MP3, 0.25 for AAC, 0.10 for Opus). A paired comparison of
two encoder settings at 128~kbit/s gives a mean MUSHRA difference of $+0.96$ $[+0.17, +1.75]$
with the reference and $+0.95$ $[+0.16, +1.73]$ here (95\,\% confidence intervals over 23
items).

\paragraph{ViSQOL.} Table~\ref{tab:codec} shows that seven paired codec comparisons reach the
same conclusion with both implementations. Google's official C++ program, built from its public
repository and run only as a program (its source was not read), scored 184 further pairs: this
crate differs from it by a median of 0.0054~MOS and at most 0.053 (Pearson 0.99986), about
0.005 lower on average, with no codec standing out (median 0.0035--0.0081 per setting), and
\code{visqol-python} agrees with it to $10^{-6}$ on 181 of the 184 pairs and to 0.0048 on all,
so the Python port is a valid stand-in for the C++ program on these signals. \code{visqol-rs} was run in its audio (full-band) mode with
the same SVR model file and the same mono 48~kHz arrays; its scores are compressed upward at
low quality (Rust $\approx 1.86 + 0.60\times$ Python), and with it the comparison of AAC with and
without PNS and intensity stereo is no longer significant. Stage by stage, the band centre frequencies agree
within $4\times10^{-12}$~Hz, the SVR stage (reference per-band similarities in, MOS out) within
$3\times10^{-14}$, and the per-band similarities within a median of 0.0003.

\begin{table}[t]
\centering
\caption{Paired ViSQOL codec comparisons (mean MOS difference and 95\,\% confidence interval
over 23 items).}
\label{tab:codec}
\small
\begin{tabular}{@{}lll@{}}
\toprule
Comparison & \code{visqol-python} & \code{sori-metrics} \\
\midrule
MP3 encoder $-$ LAME, 64 kbit/s & $-0.071$ $[-0.169, +0.027]$ & $-0.071$ $[-0.171, +0.029]$ \\
MP3 encoder $-$ LAME, 96 kbit/s & $-0.176$ $[-0.269, -0.083]$ & $-0.179$ $[-0.272, -0.086]$ \\
MP3 encoder $-$ LAME, 128 kbit/s & $-0.191$ $[-0.275, -0.107]$ & $-0.194$ $[-0.278, -0.109]$ \\
MP3 encoder 128 $-$ Opus 128 & $-0.365$ $[-0.503, -0.227]$ & $-0.368$ $[-0.507, -0.229]$ \\
MP3 encoder 128 $-$ AAC 128 & $-0.130$ $[-0.190, -0.070]$ & $-0.136$ $[-0.197, -0.074]$ \\
AAC without PNS/IS $-$ AAC, 128 & $+0.093$ $[+0.012, +0.174]$ & $+0.094$ $[+0.013, +0.175]$ \\
Opus VBR $-$ CBR, 128 & $+0.005$ $[-0.015, +0.026]$ & $+0.004$ $[-0.017, +0.025]$ \\
\bottomrule
\end{tabular}
\end{table}

\paragraph{Total NMR and GstPEAQ.} The independent reference is GstPEAQ~0.6.1~\cite{Holters2015}
(Basic Version), built from its public repository and run only as a program: each pair is fed
to its GStreamer element as 48~kHz float WAV, and the model output variables it prints are
recorded; its source code was not read. On 152 pairs Total NMR differs by a median of
0.0033~dB and at most 0.014~dB, with no codec standing out (median 0.0025--0.0044~dB per
setting). GstPEAQ's own documentation states that it does not meet the conformance tolerances of
BS.1387-1, so this is agreement with a second implementation, not a conformance test. 2f
computed with the published regression from GstPEAQ's \code{ADB} and \code{AvgModDiff1}
agrees to a median of 0.003 MUSHRA points; the largest differences, up to 1.8 points, are on
the claves item, whose \code{ADB} is small and differs by up to 0.065. The project's earlier
Python implementation of Annex~2, which departs from the text in three documented places (the
scaling factor from a single frame, the centre of the last band from the Bark formula,
17\,698.9~Hz instead of the tabulated 17\,690.0~Hz, and the end of the data per channel) and
which the Rust code follows, agrees to $1.8\times10^{-14}$~dB on 322 further pairs, with eight
paired comparisons identical to three decimals.

\ifsdr
\paragraph{Source separation.} Ten 8.5~s stereo mixtures of the public clips (vocals, drums,
low-passed bass, other) with estimates made by filtering, delay, leakage of the other sources,
noise and clipping were scored as four sources and as vocals against accompaniment (60
estimates, 432 windows). The unscored windows (silent reference) coincide exactly.
\fi

\paragraph{Speed and memory.} Table~\ref{tab:speed} lists time and memory on a 2-core cloud
machine (one thread, release build).

\begin{table}[t]
\centering
\caption{Time for one 3-minute stereo pair and peak memory for a 211~s pair (48~kHz).}
\label{tab:speed}
\small
\begin{tabular}{@{}lrr@{}}
\toprule
 & 2f & ViSQOL \\
\midrule
Time, \code{sori-metrics} & 2.7 s & 7.9 s \\
Time, \code{seabass-2f} (warm / first call) & 54 / 151 s & -- \\
Time, \code{visqol-python} 3.8.0 (warm)\textsuperscript{a} & -- & 780 s \\
Time, \code{visqol-rs} 0.4.1 & -- & 124 s \\
\midrule
Memory, native, inputs read from disk & 18 MiB & 53 MiB \\
Memory, WebAssembly linear memory (inputs kept by the host) & 9 MiB & 45 MiB \\
\ifsdr
\midrule
BSS Eval v4, 3.5 min, 4 stereo sources (memory beyond inputs) & \multicolumn{2}{r}{10.5--15 s, 69 MiB} \\
\fi
\bottomrule
\end{tabular}
\par\smallskip\footnotesize \textsuperscript{a}Measured on a synthetic 3-minute pair
(chords and noise bursts, LAME 128~kbit/s), on which this crate takes 7.0--7.5~s; 10~s and
60~s excerpts took 11.9~s and 214~s, so the time grows faster than the signal length.
\end{table}

With three candidates per reference, \code{Reference} objects cut the total time to 62--74\,\%
of three separate calls.
\ifsdr
\code{museval} needed 40~s and 2.0~GiB for the first minute of a four-source song and ran out
of memory (8~GiB) on the whole 3.5 minutes.
\fi

\section{Known differences and limitations}

On a synthetic pair --- a 1~kHz sine with white noise 20~dB below it --- ViSQOL gives 1.58 here
and 3.38 in \code{visqol-python}. The difference appears to come from how near-silent spectrogram cells
are floored, a choice the outputs of \code{visqol-python} did not pin down; it matters only where
most of the spectrogram is far below the signal peak. On the 368 music pairs the largest
difference is 0.053 MOS and the per-band similarities agree to a median of 0.0003, so music is
not affected; whether Google's C++ program behaves like \code{visqol-python} on this pair was
not checked. 2f saturates near 100 at high quality: at 320~kbit/s MP3 it falls below 100 only
when \code{ADB} exceeds about 0.63, so it separates good encodings poorly. ViSQOL scores are 0.006 lower on average than those of
\code{visqol-python} on the 368 pairs, mostly from the
lowest (50~Hz) and the highest bands. For 2f, frames right after digital silence at the start
of a signal differ slightly (largest effect $+0.53$ MUSHRA on the 92 pairs), and
\code{AvgModDiff1} is 5--7\,\% lower on 6~ms synthetic clicks (within 1\,\% on music). Only the
outputs these metrics need are computed (no ODG, no ViSQOL speech mode), and only 48~kHz input
is accepted; resampling is left to the caller.
\ifsdr
For BSS Eval, only the v4 image criteria are provided (no framewise filters, no permutation
search), and singular normal equations (for example a mono source copied to both channels) are
regularised, which makes such scores incomparable with other implementations.
\fi

\section{Availability}\label{sec:availability}

The source code is available under MIT OR Apache-2.0 at
\url{https://github.com/p14jeffwest/sori-metrics}, and releases are published on crates.io as \code{sori-metrics}~\cite{sorimetrics};
release 0.4.0 is archived on Zenodo with the DOI
\href{https://doi.org/10.5281/zenodo.25653295}{10.5281/zenodo.25653295}. The minimum supported
Rust version is 1.85.
The repository contains the bundled reference outputs, the tests that compare with them, and
command-line examples. PEAQ\textsuperscript{\textregistered} is a registered trademark of OPTICOM
GmbH; this work is not affiliated with or endorsed by OPTICOM, ITU, Google, or the authors of
the reference tools.

\section{Use of generative AI}

The author conceived \code{sori-metrics} and set its scope and constraints: a dependency-free Rust
library for music (audio-mode metrics only), implemented from the published descriptions without reading the source code of the
reference tools (parts of \code{visqol-rs}, a third-party port not used as a reference, were read while
it was evaluated as a dependency), and validated against the outputs of the reference
tools. The author chose which metrics to include (2f, ViSQOL v3 audio mode, Total NMR and later
SDR/SI-SDR), decided to write the ViSQOL implementation independently after evaluating an
existing Rust port, and chose the publication route. Within these decisions, the source code,
tests, documentation and the first draft of this paper were written by AI coding agents
(Anthropic's Claude Opus models, through Claude Code) under the author's direction. The author
reviewed the validation results, inspected selected parts of the code, revised the manuscript,
checked every reference against its source, and takes full responsibility for the content.

\section*{Acknowledgements and competing interests}\label{sec:ack}

The ViSQOL SVR model file is Google LLC's audio-mode model, included unchanged under the Apache
License 2.0. The test items come from ODAQ, vocadito and OpenGameArt under their respective
licences. The author received no specific funding for this work. The author also develops the
MP3 encoder used in the validation set (\code{sori-mp3}), which is offered under GPL-3.0 and
commercial licences; the author declares no other competing interests.

\bibliographystyle{unsrtnat}
\bibliography{references}

\end{document}